\documentclass[aps,prd,showpacs,twocolumn,10pt,superscriptaddress,floatfix,nofootinbib,longbibliography]{revtex4-1}
\usepackage{amssymb,amsfonts,amsmath,bm,bbm}
\usepackage{graphicx}
\usepackage{dcolumn}
\usepackage[
colorlinks=true,
linkcolor=blue,  
breaklinks=true,
urlcolor=blue,
citecolor=blue]{hyperref}
\usepackage{bbold}
\usepackage{epstopdf}
\usepackage{CJK}
\usepackage{minted}  

\newcommand{\be}{
\begin{equation}}
\newcommand{\ee}{
\end{equation}}
\newcommand{\bea}{
\begin{eqnarray}}
\newcommand{\eea}{
\end{eqnarray}}
\newcommand{\bal}{
\begin{equation}}
\newcommand{\eal}{
\end{equation}}

\newcommand{\Tr}{\operatorname{Tr}}

\newcommand{\HNUST}{\affiliation{
Hunan Provincial Key Laboratory of Intelligent Sensors and Advanced Sensor Materials, \\ School of Physics and Electronics, Hunan University of Science and Technology, Xiangtan 411201, China}}

\newcommand{\HNUSTchem}{\affiliation{
School of Chemistry and Chemical Engineering, Hunan University of Science and Technology, Xiangtan 411201, China}}

\newcommand{\HU}{\affiliation{
School for Theoretical Physics, School of Physics and Electronics, Hunan University, Changsha 410082, China }}

\newcommand{\LZU}{\affiliation{
School of Nuclear Science and Technology, Lanzhou University, Lanzhou 730000, China
}}

\begin{document}

\title{ Thermodynamics and response functions of isospin-dense QCD in chiral perturbation theory
}

\small

\author{Zhi-Jun Ma}\HNUSTchem\HNUST

\author{Zhen-Yan Lu}
\email
{luzhenyan@hnust.edu.cn}
\HNUST

\author{Zhen Fang}\email{zhenfang@hnu.edu.cn}\HU

\author{Yang Huang}\HNUST

\author{Shi-Jie Zhang}\HNUST

\author{Xiang-Duo Yan}\HNUST

\author{Shu-Peng Wang}
\email{wsp@mail.hnust.edu.cn}\HNUST\LZU

\date{\today}

\begin{abstract}
We investigate the zero-temperature thermodynamics of two-flavor QCD at finite isospin chemical potential within chiral perturbation theory (CHPT) through next-to-leading order (NLO). By comparing leading-order (LO) and NLO predictions for the isospin density, isospin susceptibility, energy density, squared speed of sound, and polytropic index, we assess the applicability of the truncated chiral expansion beyond bulk thermodynamic observables. Both orders reproduce the Silver-Blaze behavior below $\mu_I=m_\pi$ and the second-order onset of pion condensation. The polytropic index exhibits a broad maximum shortly above the condensation threshold at both orders. The NLO correction modestly improves the agreement of the isospin density with lattice QCD results. However, the thermodynamic response functions exhibit a stronger sensitivity to the chiral truncation. In particular, the NLO prediction for the squared speed of sound exceeds the causal bound $c_s^2\leq 1$ while the isospin susceptibility remains positive. At larger chemical potentials, the NLO susceptibility vanishes at $\mu_I/m_\pi\simeq 4.0$ and becomes negative thereafter. Correspondingly, the normalized NLO energy density crosses below the free-quark Stefan--Boltzmann limit at $\mu_I/m_\pi\simeq 4.28$, compared with $\mu_I/m_\pi\simeq 5.14$ at LO. The exact thermodynamic identities $d\epsilon/d\mu_I=\mu_I\chi_I$ and $c_s^2=n_I/(\mu_I\chi_I)$ connect these features to a decreasing energy density and a singular sound-speed response as the susceptibility approaches zero. These unphysical features indicate a breakdown of the NLO extrapolation beyond its domain of reliability, rather than an instability or acausal propagation of QCD matter. Our results indicate that thermodynamic response functions, together with stability and causality constraints, provide sensitive and complementary diagnostics of the applicability of CHPT at finite isospin chemical potential.
\end{abstract}

\maketitle

\section{Introduction}
\label{sec:introduction}

Quantum chromodynamics (QCD), the fundamental theory
of strong interactions, governs the properties and
phase structure of strongly interacting matter under
extreme conditions
\cite{Gross:2022hyw,Brambilla:2014jmp,ALICE:2022wpn,
Gelis:2021zmx,Chen:2024aom,Altmann:2024icx,Monni:2021rcz}.
Understanding its equation of state and thermodynamic
response is essential for connecting microscopic
interactions to the macroscopic behavior of QCD matter.
Although lattice QCD provides a first-principles approach
to this problem, calculations at finite baryon chemical
potential are hindered by the fermion sign problem
\cite{deForcrand:2009zkb,Philipsen:2012nu,Aarts:2023vsf}.
In this context, QCD at finite isospin chemical potential
provides a particularly valuable framework for investigating
the equation of state and pion condensation
\cite{Mannarelli:2019hgn,Abbott:2024vhj}.
For two degenerate light-quark flavors with opposite
chemical potentials, the Euclidean fermion determinant
remains real and nonnegative, permitting direct
lattice simulations
\cite{Son:2000xc,Kogut:2001id,Kogut:2002tm}.
At zero temperature, the ground state remains
independent of $\mu_I$ below the charged-pion mass,
exhibiting the Silver-Blaze property.
At $\mu_I=m_\pi$, the system undergoes a second-order
transition to a pion-condensed phase
\cite{Son:2000xc,Splittorff:2000mm,Toublan:2004ks}.
Finite-isospin QCD therefore provides a useful testing ground for low-energy effective theories. It also offers complementary insights into isospin-asymmetric strongly interacting matter, with broader connections to heavy-ion collisions and astrophysical environments, particularly neutron stars
\cite{Aryal:2020ocm,Bandyopadhyay:2026anw,Sorensen:2023zkk,MUSES:2023hyz}.

At low energies, chiral perturbation theory (CHPT)
provides a systematic and model-independent description
of QCD based on its spontaneously broken chiral symmetry
and an expansion in momenta and light-quark masses
\cite{Gasser:1983yg,Gasser:1984gg,
Pich:1995bw,Scherer:2002tk,Scherer:2012xha}.
Its predictive power has been established through
a broad range of low-energy observables, including
$\pi\pi$ scattering lengths
\cite{Bijnens:1997vq,Colangelo:2001df,NA482:2010dug},
the pion electromagnetic form factor and charge radius
\cite{Bijnens:1998fm}, and the charged-pion polarizability
\cite{COMPASS:2014eqi}.
In the anomalous sector, CHPT also describes
the neutral-pion two-photon decay
$\pi^0\to\gamma\gamma$, with predictions for
the decay width in agreement with experimental
measurements
\cite{Goity:2002nn,Kampf:2009tk,PrimEx-II:2020jwd}.
The predicted quark-mass dependence of pion masses
and decay constants has been tested against
lattice-QCD results \cite{ETM:2007xow},
while calculations of the QCD topological
susceptibility at zero and low temperatures
provide further comparisons with lattice results
\cite{GrillidiCortona:2015jxo,Lu:2020rhp,Lu:2026fhg}.
These achievements support the use of CHPT
as a controlled description of QCD within
its low-energy domain
\cite{Ananthanarayan:2023gzw}.
At finite isospin chemical potential, $\mu_I$
is introduced as the temporal component of
an external vector source \cite{Son:2000xc},
allowing the same framework to describe pion
condensation and its low-energy excitations
\cite{Carignano:2016rvs,Carignano:2016lxe,
Adhikari:2019mdk,Adhikari:2020ufo}.
Following the leading-order (LO) analysis
of Son and Stephanov \cite{Son:2000xc},
next-to-leading-order (NLO) calculations
incorporated one-loop fluctuations and
renormalized low-energy constants, yielding
predictions for the equation of state,
isospin density, condensates, and excitation
spectrum
\cite{Adhikari:2019mdk,Adhikari:2019zaj,
Lepori:2019vec,Adhikari:2020kdn,Adhikari:2020ufo}.
The pressure, speed of sound, and low-energy
Goldstone dynamics have also been investigated
beyond LO \cite{Andersen:2023ivj},
and the effective Lagrangian at finite $\mu_I$
has been further examined to account for
additional symmetry-allowed operators
\cite{GomezNicola:2022asf}.
These developments provide the basis for
quantitative comparisons with lattice QCD
and for assessing the limitations of
the chiral expansion as $\mu_I$ increases.

Complementary lattice-QCD studies have provided
important benchmarks for the thermodynamics
of finite-isospin matter
\cite{Kogut:2002se,Detmold:2012wc,
Brandt:2017oyy,Brandt:2018bwq,
Brandt:2022hwy,Abbott:2023coj}.
Of particular interest is the enhancement
of the squared speed of sound above the
conformal value $c_s^2=1/3$ in the
pion-condensed phase, together with its
nonmonotonic behavior over a broader range
of chemical potentials
\cite{Brandt:2022hwy,Abbott:2023coj}.
Related lattice studies of dense two-color
QCD offer a complementary setting for
investigating the response of strongly
interacting matter at low temperatures
\cite{Iida:2024irv}.
The equation of state and sound-speed
behavior have also been investigated
using effective models and nonperturbative
approaches
\cite{He:2005nk,He:2008aq,Zhang:2006dn,
Mukherjee:2006hq,Wang:2017vis,
Nishihara:2014nva,Kovensky:2024oqx,
Avancini:2019ego,Lopes:2021tro,Lu:2021hvw,Rehberg-Juditzky:2026nwy,Zhang:2025stm,Ayala:2023cnt,Chao:2018czo}.
More recent studies have examined
the origin of the sound-speed peak,
the role of medium effects, and
the description of lattice thermodynamics
within effective models
\cite{Ayala:2023mms,Kojo:2024sca,
Brandt:2025tkg,Lopes:2025rvn,Ayala:2024sqm},
as well as thermal modifications
of the peak and deviations from
conformal behavior
\cite{Chiba:2024cny,Chiba:2023ftg,XavierdeAzeredo:2026wlq}.
Together, these investigations emphasize
that thermodynamic response contains
information beyond the magnitude of
the pressure or density.
For CHPT, they motivate a more specific
question: how reliably does a truncated
low-energy expansion describe this response
as $\mu_I$ moves away from the
pion-condensation threshold?
Existing comparisons indicate useful
agreement with lattice thermodynamics
at low $\mu_I$, with deviations emerging
as the chemical potential increases
and with the extent of agreement
depending on the observable
\cite{Carignano:2016rvs,Adhikari:2019zaj,
Andersen:2023ivj}.
This observable dependence calls for
a joint assessment of bulk thermodynamic
quantities and their response functions.

Relatively small NLO corrections to
bulk thermodynamic quantities do not,
by themselves, establish the reliability
of the associated response functions.
In particular, agreement with the
isospin density constrains the first
derivative of the pressure, but does
not ensure that its curvature is
equally well described.
The isospin susceptibility,
$\chi_I=\partial n_I/\partial\mu_I
=\partial^2P/\partial\mu_I^2$,
therefore provides a useful diagnostic
of the truncated chiral expansion.
At zero temperature, the exact identities
$d\epsilon/d\mu_I=\mu_I\chi_I$ and
$c_s^2=n_I/(\mu_I\chi_I)$ connect
this susceptibility to the evolution
of the energy density and the stiffness
of the equation of state.
The sound speed can consequently
become particularly sensitive to
changes in the susceptibility when
the latter becomes small.
Thermodynamic stability requires
the equilibrium pressure to be convex
in $\mu_I$, whereas causality requires
$c_s^2\leq1$ in units where $c=1$.
For a regular pion-condensed state
with $\mu_I>0$ and $n_I>0$, stability
requires $\chi_I>0$, while the causal
bound further requires
$\mu_I\chi_I\geq n_I$.
A positive susceptibility is thus
insufficient to guarantee a causal
sound-speed response.
Unlike an enhancement above the
conformal value $c_s^2=1/3$, which
does not itself violate a consistency
condition, a sound speed exceeding
unity or a negative susceptibility
is incompatible with a stable,
causal equilibrium description.
These requirements provide complementary
tests of the NLO extrapolation.
Their satisfaction is necessary
for physical consistency, but does
not replace an assessment of chiral
convergence or comparison with
lattice-QCD results.

In this work, we investigate the
zero-temperature equation of state
and thermodynamic response of
finite-isospin matter within two-flavor
CHPT through NLO.
Starting from the renormalized effective
potential, we calculate the isospin
density, susceptibility, energy density,
squared speed of sound, and effective
polytropic index
$\gamma=d\ln P/d\ln\epsilon$.
By comparing LO and NLO predictions
and confronting the isospin density
with lattice-QCD results, we examine
whether modest corrections to bulk
observables are accompanied by
a reliable thermodynamic response.
For the parameter set considered,
the extrapolated NLO sound speed
exceeds the causal limit while
the susceptibility remains positive.
At larger chemical potentials,
the susceptibility vanishes and
subsequently becomes negative,
entailing a singular sound-speed
response and a decreasing energy
density on the continued branch.
These features signal a loss
of reliability of the truncated
NLO extrapolation rather than
a physical instability of QCD matter.
Our analysis identifies thermodynamic
response functions as sensitive
diagnostics of chiral truncation
effects and shows how stability
and causality complement lattice
comparisons in assessing the
applicability of CHPT at finite
isospin chemical potential.

The remainder of this paper is organized
as follows.
Section~\ref{sec:CHPT} introduces
the two-flavor chiral effective theory
and the renormalized NLO effective
potential.
Section~\ref{sec:numerical} presents
the numerical results for the equation
of state and thermodynamic response,
including comparisons with lattice
data and an assessment of stability
and causality.
Finally, Sec.~\ref{sec:conclusions}
summarizes our findings and their
implications for the applicability
of CHPT.

\section{Chiral effective theory at finite isospin density}
\label{sec:CHPT}

\subsection{Chiral Lagrangian and renormalization}

The low-energy dynamics of two-flavor QCD
is described by CHPT in terms of the nonlinear field
$\Sigma\in SU(2)$, which transforms as
$\Sigma\rightarrow L\Sigma R^\dagger$
under $SU(2)_L\times SU(2)_R$.
We work in the isospin-symmetric limit,
$m_u=m_d=\bar m$, with
$\bar m=(m_u+m_d)/2$, and neglect
electromagnetic interactions.
The LO pion mass parameter is defined by
$M^2=2B_0\bar m$, where $B_0$ is related
to the quark condensate in the chiral limit.
The parameter $M$ differs from the physical
pion mass by higher-order corrections
in the chiral expansion.

The LO chiral Lagrangian is
\begin{equation}
\mathcal L_2=
\frac{f^2}{4}
\Tr(\nabla_\mu\Sigma^\dagger\nabla^\mu\Sigma)
+
\frac{f^2}{4}
\Tr(\chi^\dagger\Sigma+\Sigma^\dagger\chi),
\label{eq:L2}
\end{equation}
where $f$ is the pion decay constant in
the chiral limit and
$\chi=2B_0\mathcal M_q=M^2\mathbf 1$,
with $\mathcal M_q=\bar m\,\mathbf 1$
denoting the quark mass matrix.

The isospin chemical potential is
introduced through the temporal component
of an external vector source
\cite{Son:2000xc,Carignano:2016rvs},
\begin{equation}
v_\mu
=
\delta_{\mu0}\frac{\mu_I\tau_3}{2},
\label{eq:vmu}
\end{equation}
where $\mu_I=\mu_u-\mu_d$.
The corresponding covariant derivatives are
\begin{align}
\nabla_\mu\Sigma
&=
\partial_\mu\Sigma-i[v_\mu,\Sigma],
\label{eq:covder}
\\
\nabla_\mu\Sigma^\dagger
&=
\partial_\mu\Sigma^\dagger
-i[v_\mu,\Sigma^\dagger].
\end{align}
Thus, although the light-quark masses
are degenerate, the isospin chemical
potential explicitly distinguishes
the third isospin direction.

At NLO, the relevant $O(p^4)$ operators
are~\cite{Gasser:1983yg,Adhikari:2019mdk}
\begin{align}
\mathcal L_4={}&
\frac{\ell_1}{4}
\left[
\Tr(\nabla_\mu\Sigma^\dagger
\nabla^\mu\Sigma)
\right]^2
\nonumber\\
&+
\frac{\ell_2}{4}
\Tr(\nabla_\mu\Sigma^\dagger
\nabla_\nu\Sigma)
\Tr(\nabla^\mu\Sigma^\dagger
\nabla^\nu\Sigma)
\nonumber\\
&+
\frac{\ell_3+\ell_4}{16}
\left[
\Tr(\chi^\dagger\Sigma+
\Sigma^\dagger\chi)
\right]^2
\nonumber\\
&+
\frac{\ell_4}{8}
\Tr(\nabla_\mu\Sigma^\dagger
\nabla^\mu\Sigma)
\Tr(\chi^\dagger\Sigma+
\Sigma^\dagger\chi)
\nonumber\\
&+
\mathcal L_4^{\rm contact}.
\label{eq:L4}
\end{align}
Here $\ell_1$--$\ell_4$ denote the NLO
low-energy constants (LECs).
The term $\mathcal L_4^{\rm contact}$
contains operators involving only external
sources, including the contact coupling $h_1$.
These terms are independent of the pion
field and do not contribute to
vacuum-subtracted thermodynamic observables
at fixed quark masses.
Operators involving external field strengths
also vanish for the homogeneous, static
background considered here.
Furthermore, for the degenerate mass matrix,
$\Tr(\chi^\dagger\Sigma-\Sigma^\dagger\chi)=0$
for any $\Sigma\in SU(2)$.
Consequently, the $\ell_7$ operator
vanishes identically and is omitted
from Eq.~(\ref{eq:L4}).

The ultraviolet divergences arising from
one-loop fluctuations are absorbed into
the NLO LECs.
Using dimensional regularization in
$d=3-2\varepsilon$ spatial dimensions,
the bare couplings are related to the
renormalized ones by
\begin{equation}
\ell_i=
\ell_i^r(\mu_R)
-
\frac{\gamma_i\mu_R^{-2\varepsilon}}
{2(4\pi)^2}
\left(
\frac{1}{\varepsilon}+1
\right),
\label{eq:li_renormalization}
\end{equation}
where $\mu_R$ is the renormalization scale.
The scale-independent constants
$\bar{\ell}_i$ are defined through
\begin{equation}
\ell_i^r(\mu_R)
=
\frac{\gamma_i}{2(4\pi)^2}
\left[
\bar{\ell}_i+
\ln\frac{m_\pi^2}{\mu_R^2}
\right],
\label{eq:renormalization}
\end{equation}
where $m_\pi$ denotes the vacuum pion
mass used in the matching prescription
of Sec.~\ref{sec:numerical}.
The renormalization coefficients
are~\cite{Gasser:1983yg}
\begin{equation}
\gamma_1=\frac13,\quad
\gamma_2=\frac23,\quad
\gamma_3=-\frac12,\quad
\gamma_4=2.
\label{eq:gammas}
\end{equation}
The scale dependence of the renormalized
LECs cancels that of the one-loop
contributions, ensuring that physical
observables are independent of $\mu_R$
through NLO.
The resulting vacuum-subtracted equation
of state and its thermodynamic derivatives
depend on $\ell_1$--$\ell_4$ and the LO
parameters $M$ and $f$, which are
determined from the vacuum matching
conditions in Sec.~\ref{sec:numerical}.

\subsection{Normal-phase spectrum and onset of pion condensation}
\label{sec:LOvacuum}

We now examine the LO pion spectrum
at finite isospin chemical potential.
The chemical potential $\mu_I$, introduced
through Eqs.~(\ref{eq:vmu}) and
(\ref{eq:covder}), couples to the third
component of isospin and modifies the
energies of charged excitations.
In the following, we restrict our
analysis to $\mu_I\geq0$.

In the normal phase, where the chiral
vacuum remains unrotated, the LO
dispersion relations for the charged
pions are
\begin{equation}
E_{\pi^\pm}(p)
=
\sqrt{p^2+M^2}\mp\mu_I,
\label{eq:normalcharged}
\end{equation}
whereas the neutral pion dispersion
relation remains unchanged,
\begin{equation}
E_{\pi^0}(p)
=
\sqrt{p^2+M^2}.
\label{eq:normalneutral}
\end{equation}
As $\mu_I$ increases, the excitation
energy of the positively charged pion
decreases and vanishes at zero momentum
when $\mu_I=M$.
This signals the instability of the
normal vacuum and the onset of charged-pion
condensation
\cite{Son:2000xc,Adhikari:2019mdk,
Andersen:2023ofv}.

To describe the pion-condensed phase,
we allow the chiral vacuum to rotate
in the charged-pion direction and
parameterize it as
\begin{equation}
\Sigma_0
=
\cos\alpha+i\tau_1\sin\alpha,
\label{eq:Sigma0}
\end{equation}
where $\alpha$ denotes the vacuum
rotation angle. The choice of the
$\tau_1$ direction is conventional,
since different orientations in the
$\tau_1$--$\tau_2$ plane are related
by the residual $U(1)_{I_3}$ symmetry
in the absence of an explicit
charged-pion source. The normal
phase corresponds to $\alpha=0$,
whereas $\alpha\neq0$ describes
the pion-condensed phase.

Substituting Eq.~(\ref{eq:Sigma0})
into the LO chiral Lagrangian yields
the static effective potential
\begin{equation}
V_0^{\rm LO}
=
-f^2M^2\cos\alpha
-\frac12f^2\mu_I^2\sin^2\alpha.
\label{eq:VLO}
\end{equation}
The first term favors the unrotated
vacuum, while the second favors
charged-pion condensation at
sufficiently large $\mu_I$.
Since the LO mass term depends only
on the combination $m_u+m_d$,
the strong-isospin-breaking difference
$m_d-m_u$ does not affect the LO
vacuum potential. Moreover, as
discussed in the preceding subsection,
the $l_7$ contribution vanishes
for the homogeneous charged-pion
condensate at NLO.

The equilibrium vacuum configuration
is obtained by minimizing
$V_0^{\rm LO}$ with respect to
$\alpha$. The stationarity condition
reads
\begin{equation}
\frac{\partial V_0^{\rm LO}}
{\partial\alpha}
=
f^2\sin\alpha
\left(
M^2-\mu_I^2\cos\alpha
\right)
=0.
\label{eq:LOstationarity}
\end{equation}
The solution corresponding to the
global minimum is
\begin{equation}
\bar{\alpha}
=
\begin{cases}
0,
& \mu_I\leq M,
\\[2mm]
\displaystyle
\arccos\left(\frac{M^2}{\mu_I^2}\right),
& \mu_I>M.
\end{cases}
\label{eq:alphaLO}
\end{equation}

For $\mu_I<M$, the minimum remains
at $\bar{\alpha}=0$, corresponding
to the normal phase. At $\mu_I=M$,
the curvature of the potential
at the origin vanishes,
\begin{equation}
\left.
\frac{\partial^2V_0^{\rm LO}}
{\partial\alpha^2}
\right|_{\alpha=0}
=
f^2(M^2-\mu_I^2),
\label{eq:LOcurvature}
\end{equation}
and the charged-pion excitation
becomes gapless. For $\mu_I>M$,
the minimum moves continuously
away from the origin, indicating
a second-order transition to the
pion-condensed phase. The nonzero
condensate spontaneously breaks
the residual $U(1)_{I_3}$ symmetry,
giving rise to a superfluid phase
with a Goldstone mode.

The LO critical chemical potential
is therefore
$\mu_{I,\mathrm{LO}}^c=M$.
Beyond LO, the charged-pion mass
receives quantum corrections, and
the physical onset of condensation
is determined by
$\mu_I^c=m_{\pi}$ through NLO.
The distinction between the LO
mass parameter $M$ and the physical
charged-pion mass is essential for
a consistent comparison of the
LO and NLO thermodynamic predictions.
The corresponding quantum corrections
to the effective potential are
considered below.

\subsection{Pion fluctuations and the renormalized NLO effective potential}
\label{sec:NLOpotential}

We now construct the renormalized NLO effective
potential by expanding the chiral Lagrangian around
the rotated vacuum introduced in the preceding
subsection. Following Refs.~\cite{Adhikari:2019mdk,
Andersen:2023ivj}, the pion fluctuations are
parameterized as
\begin{equation}
\Sigma=A_\alpha U^2 A_\alpha,
\quad
A_\alpha=e^{i\alpha\tau_1/2},
\quad
U=e^{i\phi_a\tau_a/(2f)},
\label{eq:rotatedfluct}
\end{equation}
where $\phi_a$ denotes the pion fluctuation fields.
This parameterization ensures canonical normalization
of the quadratic kinetic terms and is particularly
convenient in the pion-condensed phase, where
the finite vacuum angle induces mixing between
the charged pion modes.

Expanding the LO Lagrangian to quadratic order
in the pion fields yields the mass parameters
\begin{align}
m_1^2
&=M^2\cos\alpha-\mu_I^2\cos2\alpha,
\nonumber\\
m_2^2
&=M^2\cos\alpha-\mu_I^2\cos^2\alpha,
\nonumber\\
m_3^2
&=M^2\cos\alpha+\mu_I^2\sin^2\alpha,
\nonumber\\
m_{12}
&=2\mu_I\cos\alpha.
\label{eq:masses}
\end{align}
The parameter $m_{12}$ characterizes the mixing
between the two charged pion fields induced
by the isospin chemical potential.
The corresponding inverse propagators are
\begin{align}
D_{12}^{-1}(P)
&=
\begin{pmatrix}
P^2-m_1^2 & ip_0m_{12}\\
-ip_0m_{12} & P^2-m_2^2
\end{pmatrix},
\nonumber\\
D_{33}^{-1}(P)
&=P^2-m_3^2,
\label{eq:propagator}
\end{align}
where $P=(p_0,\mathbf p)$ and
$P^2=p_0^2-\mathbf p^2$.
The neutral pion remains decoupled at
quadratic order, whereas the charged
sector contains two mixed modes.

The excitation energies follow from the
poles of the propagators. Diagonalizing
the charged sector gives
\begin{align}
E_{\pi^\pm}^2(p)
={}&
p^2+\frac12
\left(m_1^2+m_2^2+m_{12}^2\right)
\nonumber\\
&\mp
\sqrt{
p^2m_{12}^2
+\frac{
\left(m_1^2+m_2^2+m_{12}^2\right)^2
}{4}
-m_1^2m_2^2
},
\label{eq:chargeddisp}
\end{align}
while the neutral-pion dispersion relation is
\begin{equation}
E_{\pi^0}^2(p)=p^2+m_3^2.
\label{eq:neutraldisp}
\end{equation}
In the stable normal phase, where $\alpha=0$,
these expressions reproduce the dispersion
relations given in
Eqs.~(\ref{eq:normalcharged})
and (\ref{eq:normalneutral}).
In the condensed phase, the charged fields
mix, and the resulting excitations cannot
in general be identified with the vacuum
$\pi^\pm$ states separately.

On the LO condensed background,
$\cos\bar{\alpha}=M^2/\mu_I^2$,
one obtains $m_2^2=0$.
Consequently, the lower charged branch
is gapless at zero momentum. Its
small-momentum dispersion is
\begin{equation}
E_{\pi^+}(p)
=
c_Gp+\mathcal{O}(p^3),
\label{eq:Goldstone_disp}
\end{equation}
with
\begin{equation}
c_G^2=
\frac{\mu_I^4-M^4}
{\mu_I^4+3M^4}.
\label{eq:Goldstone_velocity}
\end{equation}
This is the Goldstone mode associated
with spontaneous breaking of the residual
$U(1)_{I_3}$ symmetry in the pion-condensed
phase. The remaining two modes are gapped.
The dispersion relations above are obtained
from the LO quadratic Lagrangian and provide
the fluctuation spectrum entering the NLO
one-loop effective potential.

At zero temperature, the effective potential
through $O(p^4)$ consists of the LO static
contribution, the tree-level NLO terms,
and the one-loop zero-point contribution,
\begin{equation}
V_{\rm eff}
=
V_2+V_4^{\rm static}+V_1,
\label{eq:Vdecomposition}
\end{equation}
where
\begin{equation}
V_1=
\frac12\int\frac{d^3p}{(2\pi)^3}
\left(
E_{\pi^+}+E_{\pi^-}+E_{\pi^0}
\right).
\label{eq:Vone_loop}
\end{equation}
The zero-point integral is ultraviolet
divergent and must be renormalized
consistently with the NLO chiral Lagrangian.

To isolate the divergent contributions
from the charged sector, we introduce
the auxiliary squared masses
\begin{align}
\widetilde m_1^2
&=
m_1^2+\frac{m_{12}^2}{4}
=m_3^2,
\nonumber\\
\widetilde m_2^2
&=
m_2^2+\frac{m_{12}^2}{4}
=M^2\cos\alpha,
\label{eq:tildemasses}
\end{align}
and the corresponding auxiliary energies
\begin{equation}
E_i(p)=\sqrt{p^2+\widetilde m_i^2},
\qquad i=1,2.
\label{eq:auxiliary_energies}
\end{equation}
The sum $E_1+E_2$ reproduces the
ultraviolet behavior of
$E_{\pi^+}+E_{\pi^-}$ through the
terms responsible for the divergences.
The remaining finite contribution is
\begin{equation}
V_{\rm fin}
=
\frac12\int\frac{d^3p}{(2\pi)^3}
\left(
E_{\pi^+}+E_{\pi^-}-E_1-E_2
\right).
\label{eq:Vfin}
\end{equation}
The ultraviolet divergences from
the auxiliary charged modes and
the neutral-pion zero-point
contribution are absorbed into
the renormalized NLO low-energy
constants.

After renormalization, the
zero-temperature effective potential
through NLO can be expressed as
\cite{Adhikari:2019mdk}
\begin{align}
V_{\rm eff}(\alpha,\mu_I)
={}&
-f^2M^2\cos\alpha
-\frac12f^2\mu_I^2\sin^2\alpha
\nonumber\\
&-
\frac{3M^4\cos^2\alpha}
{4(4\pi)^2}
\left[
\frac12
-\frac13\bar l_3
+\frac43\bar l_4
\right.
\nonumber\\
&\left.
\hspace{1.0cm}
+\frac13\ln\frac{M^2}{\widetilde m_2^2}
+\frac23\ln\frac{M^2}{m_3^2}
\right]
\nonumber\\
&-
\frac{M^2\mu_I^2\cos\alpha\sin^2\alpha}
{(4\pi)^2}
\left[
\frac12+\bar l_4
+\ln\frac{M^2}{m_3^2}
\right]
\nonumber\\
&-
\frac{\mu_I^4\sin^4\alpha}
{2(4\pi)^2}
\left[
\frac12
+\frac13\bar l_1
+\frac23\bar l_2
+\ln\frac{M^2}{m_3^2}
\right]
\nonumber\\
&+V_{\rm fin}.
\label{eq:VNLO}
\end{align}
The explicit renormalization-scale
dependence cancels between the loop
contributions and the renormalized
LECs, rendering the effective potential
scale independent through $O(p^4)$.
The barred constants are defined
using the physical charged-pion mass
as the reference scale, consistently
with the vacuum matching prescription
employed below. Replacing the reference
mass $M$ by $m_{\pi}$ in the
definition of the barred constants
changes the potential only beyond
NLO accuracy.

In the normal vacuum, $\alpha=0$,
the renormalized potential reduces to
\begin{equation}
V_{\rm vac}
=
-f^2M^2
-
\frac{3M^4}{4(4\pi)^2}
\left(
\frac12
-\frac13\bar l_3
+\frac43\bar l_4
\right).
\label{eq:Vvac}
\end{equation}
This expression is independent of
$\mu_I$ in the normal phase,
reflecting the Silver-Blaze property
at zero temperature.
The vacuum-subtracted effective
potential is therefore defined by
\begin{equation}
\Delta V_{\rm eff}(\alpha,\mu_I)
=
V_{\rm eff}(\alpha,\mu_I)
-
V_{\rm vac}.
\label{eq:Vsub}
\end{equation}
The equilibrium pressure is obtained
as $P=-\Delta V_{\rm eff}$,
evaluated at the minimum of the
effective potential.

An important consistency condition
concerns the location of the
pion-condensation threshold.
Expanding the NLO effective potential
around the normal vacuum gives
\begin{equation}
V_{\rm eff}(\alpha,\mu_I)
=
V_{\rm vac}
+a_2(\mu_I)\alpha^2
+a_4(\mu_I)\alpha^4
+\mathcal{O}(\alpha^6).
\label{eq:Landau_NLO}
\end{equation}
When expressed in terms of the
physical charged-pion mass and
decay constant, the quadratic
coefficient becomes
\begin{equation}
a_2(\mu_I)
=
\frac{f_\pi^2}{2}
\left(
m_{\pi}^2-\mu_I^2
\right)
\label{eq:a2_NLO}
\end{equation}
through NLO. Together with a
positive quartic coefficient
at the critical point, this
establishes the second-order
onset of pion condensation at
$\mu_I^c=m_{\pi}$,
rather than at the LO mass
parameter $M$.

For the numerical analysis, we
determine the equilibrium condensate
angle by minimizing the renormalized
NLO effective potential,
\begin{equation}
\alpha_{\rm gs}(\mu_I)
=
\underset{\alpha}{\operatorname{argmin}}\,
V_{\rm eff}(\alpha,\mu_I).
\label{eq:alpha_NLO}
\end{equation}
This prescription ensures that
the thermodynamic observables
are evaluated consistently on
the same equilibrium branch.

It is useful to clarify the
relation between this procedure
and a strict perturbative
expansion about the LO vacuum.
Away from the critical region,
the NLO shift of the stationary
angle modifies the minimized
potential only at
$\mathcal{O}(p^6)$.
Thus, evaluating the $O(p^4)$
potential at the LO minimum
and minimizing the truncated
NLO potential agree through
NLO for the equilibrium pressure,
within the domain where the
perturbative expansion is regular.
The latter prescription includes
some formally higher-order
contributions but provides a
consistent numerical definition
of the equilibrium branch and
its thermodynamic derivatives.

The distinction becomes particularly
relevant near the condensation
threshold, where the curvature
of the LO potential vanishes,
and at larger chemical potentials,
where higher-order corrections
may become significant.
In the following, the pressure
and its derivatives are evaluated
using the equilibrium branch
obtained from Eq.~(\ref{eq:alpha_NLO}).
This provides a common basis
for examining the equation of
state, thermodynamic response
functions, and the reliability
of the NLO chiral description.

\section{Numerical calculations and results}
\label{sec:numerical}

We perform numerical calculations within SU(2) chiral
perturbation theory (CHPT) at finite isospin chemical potential,
using near-physical inputs for the pion mass and decay constant.
We compare the LO and NLO predictions to assess
the effects of quantum corrections on the equation
of state and its thermodynamic response functions.
The numerical inputs and the corresponding
NLO-matched parameters are summarized in
Table~\ref{tab:parameters}. The scale-independent
low-energy constants (LECs) $\bar{\ell}_i$
($i=1,\ldots,4$) parameterize the renormalized
$O(p^4)$ interactions in SU(2) CHPT.
In particular, $\bar{\ell}_3$ and $\bar{\ell}_4$
govern the NLO corrections to the pion mass
and decay constant, respectively, while
$\bar{\ell}_1$ and $\bar{\ell}_2$ contribute
to the momentum-dependent interactions.
The contact coupling $h_1$ contributes only
to terms independent of $\mu_I$ and the
condensate angle and therefore cancels
from the vacuum-subtracted thermodynamic quantities.

To determine $M$ and the pion decay constant
$f$ in the chiral limit, we match the NLO
expressions for the pion mass and decay constant
to their respective input values. Neglecting
explicit electromagnetic contributions,
these relations are
\begin{align}
m_\pi^2
&=
M^2\left[
1+\frac{M^2}{32\pi^2f^2}
\ln\frac{M^2}{\mu_R^2}
+\frac{2M^2}{f^2}\ell_3^r(\mu_R)
\right]
+\mathcal{O}(p^6),
\label{eq:mpipm_nlo}
\\
f_\pi^2
&=
f^2+2M^2\ell_4^r(\mu_R)
-\frac{M^2}{8\pi^2}
\ln\frac{M^2}{\mu_R^2}
+\mathcal{O}(p^4),
\label{eq:fpi_nlo}
\end{align}
where $\mu_R$ denotes the renormalization scale
and $\ell_i^r(\mu_R)$ are the renormalized LECs.

The pion-mass input is taken from the
Flavour Lattice Averaging Group (FLAG),
which gives the isospin-symmetric QCD pion mass
$m_\pi=134.8(3)~{\rm MeV}$ after
subtracting the electromagnetic self-energy
\cite{Aoki:2016frl}. We identify this value
with $m_\pi$ in the matching relations.
For the pion decay constant, we use the
experimentally inferred value from charged-pion
leptonic decay reported in the PDG 2025 update,
$f_{\pi^-}^{\rm exp}=130.56(2)(4)(13)~{\rm MeV}$
\cite{ParticleDataGroup:2024cfk}. Since the PDG
adopts the convention $f_\pi\simeq130~{\rm MeV}$,
we convert this value to the normalization
convention used in SU(2) CHPT according to
 $f_\pi=f_{\pi^-}^{\rm exp}/\sqrt{2}=92.32(10)~{\rm MeV}$, where the uncertainty is obtained by combining
the three quoted uncertainties in quadrature
before applying the normalization conversion.

The renormalized couplings can be expressed
in terms of the scale-independent constants as
\begin{align}
\ell_3^r(\mu_R)
&=
-\frac{1}{64\pi^2}
\left[
\bar{\ell}_3+
\ln\frac{m_\pi^2}{\mu_R^2}
\right],
\\
\ell_4^r(\mu_R)
&=
\frac{1}{16\pi^2}
\left[
\bar{\ell}_4+
\ln\frac{m_\pi^2}{\mu_R^2}
\right].
\end{align}
Here the barred constants are defined using
$m_\pi$ as the reference scale.
We choose $\mu_R=770~{\rm MeV}$. Substituting these
relations into Eqs.~(\ref{eq:mpipm_nlo}) and
(\ref{eq:fpi_nlo}), and consistently neglecting
terms beyond NLO, gives
\begin{align}
m_\pi^2
&=
M^2\left[
1-\frac{M^2}{32\pi^2f^2}\bar{\ell}_3
\right]
+\mathcal{O}(p^6),
\label{eq:mpipm_barred}
\\
f_\pi^2
&=
f^2+
\frac{M^2}{8\pi^2}\bar{\ell}_4
+\mathcal{O}(p^4).
\label{eq:fpi_barred}
\end{align}
The explicit dependence on the renormalization
scale cancels at the order considered.
These relations provide the matching conditions
used in the numerical analysis. We determine $M$ and $f$ by simultaneously solving
Eqs.~(\ref{eq:mpipm_barred}) and
(\ref{eq:fpi_barred}), selecting the solution
continuously connected to the LO limit.
The resulting parameters are listed in
Table~\ref{tab:parameters}. The uncertainties
in $M$ and $f$ are obtained through linear
error propagation of the quoted uncertainties
in $m_\pi$, $f_\pi$, $\bar{\ell}_3$,
and $\bar{\ell}_4$, treated as independent.
The uncertainty in $M$ is dominated by that
of $\bar{\ell}_3$, whereas that in $f$
is primarily determined by $\bar{\ell}_4$.

We emphasize that electromagnetic interactions
are not explicitly included in the effective
potential. Consequently, the pion mass and
decay constant inputs serve as phenomenological
matching prescriptions rather than precision
determinations of the corresponding pure-QCD
parameters. In particular, the pion mass is taken
in the isospin-symmetric QCD limit, whereas
the decay constant is inferred from charged-pion
leptonic decay with radiative corrections accounted
for in its experimental extraction. A fully
consistent separation of strong and electromagnetic
contributions would require electromagnetic-subtracted
inputs defined within a specified QCD--QED
matching scheme. Furthermore, the quoted
uncertainties account only for the propagation
of the input uncertainties and do not include
higher-order chiral corrections or systematic
uncertainties associated with the matching
prescription. These limitations should be
distinguished from the corrections arising at NLO
when assessing the quantitative reliability of
the effective theory at increasing isospin
chemical potential.

\begin{table}[t]
\caption{
Input parameters and the corresponding NLO-matched
values of $M$ and $f$.
The pion mass corresponds to the isospin-symmetric
QCD value quoted by FLAG, while the pion decay
constant follows the convention $f_\pi\simeq92~{\rm MeV}$.
}
\label{tab:parameters}
\renewcommand{\arraystretch}{1.4}
\begin{ruledtabular}
\begin{tabular}{lc}
Parameter & Value \\
$m_\pi$ (MeV)
& $134.8\pm0.3$ \\
$f_\pi$ (MeV)
& $92.32\pm0.10$ \\
$\bar{\ell}_1$
& $-0.4\pm0.6$ \\
$\bar{\ell}_2$
& $4.3\pm0.1$ \\
$\bar{\ell}_3$
& $2.9\pm2.4$ \\
$\bar{\ell}_4$
& $4.4\pm0.2$ \\
\hline
$M$ (MeV)
& $136.364\pm1.388$ \\
$f$ (MeV)
& $86.526\pm0.318$
\end{tabular}
\end{ruledtabular}
\end{table}

\subsection{Isospin density and susceptibility}
\label{subsec:isospin_density}

We first investigate the isospin density and
susceptibility, which characterize the response
of the pion-condensed medium to variations in
the isospin chemical potential. To determine
the equilibrium state at NLO, we minimize the
renormalized effective potential
$V_{\rm eff}=V_2+V_4$ with respect to the
condensate angle $\alpha$,
\begin{equation}
\left.
\frac{\partial V_{\rm eff}}{\partial\alpha}
\right|_{\alpha=\alpha_{\rm gs}}=0,
\label{eq:alpha_stationary}
\end{equation}
where $\alpha_{\rm gs}$ denotes the global
minimum of the effective potential.
The pressure is defined relative to the
vacuum at $\mu_I=0$,
\begin{equation}
P(\mu_I)=
-V_{\rm eff}(\alpha_{\rm gs},\mu_I)
+V_{\rm eff}(0,0).
\label{eq:pressure}
\end{equation}
The isospin density then follows from
\begin{equation}
n_I=
\frac{dP}{d\mu_I}
=
-\left.
\frac{\partial V_{\rm eff}}{\partial\mu_I}
\right|_{\alpha=\alpha_{\rm gs}},
\label{eq:nIdef}
\end{equation}
where the implicit dependence of
$\alpha_{\rm gs}$ on $\mu_I$ does not
contribute to the first derivative because
of the stationarity condition
(\ref{eq:alpha_stationary}).

The onset of pion condensation is determined
by the curvature of the effective potential
around the normal vacuum. Expanding in powers
of $\alpha$, we write
\begin{equation}
V_{\rm eff}=
V_{\rm eff}(0,\mu_I)
+a_2\alpha^2+a_4\alpha^4
+\mathcal{O}(\alpha^6).
\end{equation}
Expressed in terms of the physical charged-pion
mass and decay constant, the quadratic
coefficient at NLO is
\begin{equation}
a_2=
\frac{f_\pi^2}{2}
(m_\pi^2-\mu_I^2),
\end{equation}
up to corrections beyond the order considered.
The coefficient $a_4$ is positive at the
critical point for the input parameters
adopted here. Consequently, the transition
to the pion-condensed phase remains second
order and occurs at
$\mu_I^c=m_\pi$.

At LO, the isospin density in the condensed
phase takes the analytic form
\begin{equation}
n_I^{\rm LO}
=f_\pi^2\mu_I
\left(1-\frac{m_\pi^4}{\mu_I^4}\right),
\qquad \mu_I>m_\pi,
\label{eq:nI_LO}
\end{equation}
whereas $n_I^{\rm LO}=0$ below the
condensation threshold. The LO expression
is written in terms of physical pion
parameters, while the NLO calculation
uses the corresponding chiral-limit
parameters determined by the matching
conditions discussed above.

\begin{figure}[t]
\includegraphics[width=0.48\textwidth]{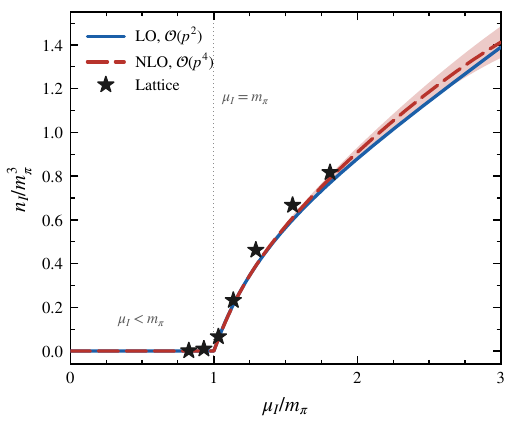}
\caption{Normalized isospin density $n_I/m_\pi^3$
as a function of $\mu_I/m_\pi$.
The blue solid and red dashed lines denote
the LO and NLO predictions, respectively,
while the black stars represent lattice
QCD results~\cite{Brandt:2018bwq}. The shaded band indicates
the uncertainty in the NLO prediction
arising from the input parameters.
The vertical dotted line marks the
condensation threshold $\mu_I=m_\pi$.
}
\label{fig:nImp3}
\end{figure}

The normalized isospin density is presented
in Fig.~\ref{fig:nImp3} as a function of the scaled
isospin chemical potential.
For $\mu_I<m_\pi$, the density vanishes,
reflecting the Silver-Blaze property
of zero-temperature QCD. At
$\mu_I=m_\pi$, the density increases
continuously from zero, signaling the
onset of charged-pion condensation.
Above the threshold, both the LO and
NLO densities increase monotonically
with increasing $\mu_I$ over the
displayed interval. The LO and NLO results remain close
near the transition, indicating a
relatively small correction to the
isospin density in this region.
The NLO prediction becomes slightly
larger than the LO result at higher
chemical potentials.
Compared with the LO result,
the NLO prediction generally provides
a better description of the lattice
QCD data~\cite{Brandt:2018bwq} over the displayed interval.
This improvement supports the inclusion
of quantum corrections in describing
the isospin equation of state.
Nevertheless, noticeable discrepancies
persist, particularly at intermediate
chemical potentials, indicating that
the NLO calculation does not fully
capture the density dependence
observed on the lattice.

We next consider the isospin
susceptibility,
\begin{equation}
\chi_I=
\frac{dn_I}{d\mu_I}
=
\frac{d^2P}{d\mu_I^2},
\label{eq:chiIdef}
\end{equation}
which measures the response of the
isospin density to changes in the
chemical potential. Unlike the
first derivative of the equilibrium
pressure, the second derivative
receives a contribution from the
implicit $\mu_I$ dependence of
the condensate angle. Using the
stationarity condition, we obtain
\begin{equation}
\chi_I=
-\left[
\frac{\partial^2V_{\rm eff}}
{\partial\mu_I^2}
-
\left(
\frac{\partial^2V_{\rm eff}}
{\partial\mu_I\partial\alpha}
\right)^2\Bigg/
\frac{\partial^2V_{\rm eff}}
{\partial\alpha^2}
\right]_{\alpha=\alpha_{\rm gs}},
\label{eq:chiI_eff}
\end{equation}
which applies along a smooth,
locally stable equilibrium branch
away from the critical point.

At LO, the isospin susceptibility is
\begin{equation}
\chi_I^{\rm LO}
=
f_\pi^2
\left(
1+\frac{3m_\pi^4}{\mu_I^4}
\right),
\qquad \mu_I>m_\pi,
\label{eq:chiI_LO}
\end{equation}
and vanishes in the normal phase.
It therefore exhibits a finite
discontinuity at the condensation
threshold, with
\begin{equation}
\chi_I^{\rm LO}(m_\pi^+)=4f_\pi^2.
\end{equation}

\begin{figure}[t]
\includegraphics[width=0.48\textwidth]{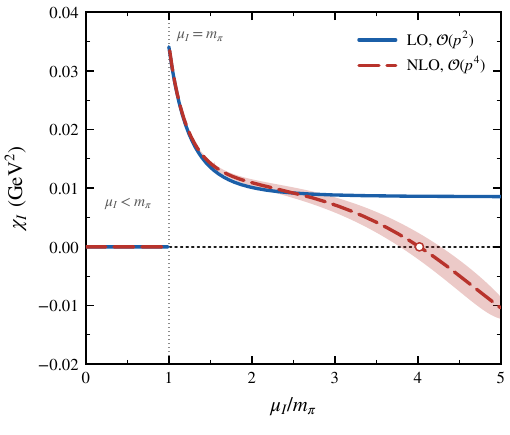}
\caption{Isospin susceptibility $\chi_I$ as a
function of $\mu_I/m_\pi$.
The blue solid and red dashed lines
represent the LO and NLO predictions,
respectively.
The shaded band indicates the uncertainty
in the NLO prediction, while the vertical
dotted line marks the condensation
threshold $\mu_I=m_\pi$.}
\label{fig:xI}
\end{figure}

As shown in Fig.~\ref{fig:xI}, the
isospin susceptibility exhibits a
stronger sensitivity to the chiral
order than the isospin density.
In the normal phase, $\chi_I=0$
as a consequence of the Silver-Blaze
property.
At the condensation threshold,
the susceptibility undergoes a finite
jump, consistent with the second-order
onset of pion condensation.
Above the threshold, both the LO and
NLO predictions decrease monotonically
with increasing $\mu_I$.
Near the onset of pion condensation,
this decreasing behavior is consistent
with the zero-temperature results
obtained within the Nambu$-$Jona-Lasinio model~\cite{Lu:2019diy}, with
reasonably close quantitative agreement
in the near-threshold region.

At LO, the susceptibility approaches
$f_\pi^2$ in the formal large-$\mu_I$
limit.
This asymptotic behavior follows from
the LO expression and should not be
interpreted as a controlled prediction
of CHPT at arbitrarily large chemical
potentials.
The NLO correction produces a stronger
suppression of $\chi_I$, leading to an
increasing deviation from the LO result
at larger $\mu_I$.
This behavior contrasts with the
comparatively modest NLO correction
to the isospin density, highlighting
the greater sensitivity of thermodynamic
response functions to higher-order
contributions. When extrapolated to sufficiently
large $\mu_I$, the NLO susceptibility
eventually becomes negative.
Since thermodynamic stability requires
$\chi_I\geq0$ for a stable homogeneous
equilibrium phase, this behavior
indicates a limitation of the truncated
chiral expansion rather than necessarily
a physical instability of QCD matter.
In particular, the zero crossing should
not be regarded as a sharp boundary
of the validity of CHPT.
Instead, it highlights the importance
of higher-order effects when extending
the NLO results beyond the low-energy
regime.

Taken together, the isospin density
and susceptibility provide complementary
tests of the chiral description.
Although the NLO correction generally
improves the agreement of the isospin
density with lattice QCD data, the
susceptibility exhibits a substantially
stronger dependence on the chiral
truncation.
Improved agreement for the density
therefore does not necessarily imply
comparable accuracy for its
thermodynamic derivatives.
This distinction is particularly
important when assessing the
predictive reliability of the chiral
equation of state beyond the vicinity
of the pion-condensation threshold.

\subsection{Equation of state and the applicability
of CHPT}
\label{subsec:eos_validity}

We now examine the energy density, squared speed of
sound, and polytropic index to further
characterize the equation of state of pion-condensed
matter. These quantities are obtained from the same
equilibrium pressure and isospin density discussed
in the preceding subsection, without introducing
additional parameters.
Their different sensitivities to the pressure
and its derivatives allow us to assess whether the
improved description of the lattice isospin density
is accompanied by a consistent thermodynamic response.

At zero temperature, the energy density is given
by the thermodynamic relation
\begin{equation}
\epsilon(\mu_I)
=
-P(\mu_I)+\mu_I n_I(\mu_I),
\label{eq:energy_density}
\end{equation}
where the pressure is defined relative to the
vacuum at $\mu_I=0$. To facilitate comparison with the high-density limit, we normalize the energy density by its Stefan--Boltzmann (SB) value for two massless quark flavors~\cite{Xia:2013caa,Graf:2015pyl},
\begin{equation}
\epsilon_{\rm SB}
=
\frac{3\mu_I^4}{32\pi^2},
\label{eq:energy_SB}
\end{equation}
where we have taken $N_c=3$ and used $\mu_u=-\mu_d=\mu_I/2$, corresponding to the convention $\mu_I=\mu_u-\mu_d$. 
The SB expression provides a free-quark
reference and should not be interpreted
as the asymptotic limit of the chiral
effective theory.

At LO, the pressure in the pion-condensed
phase is
\begin{equation}
P_{\rm LO}
=
\frac{f_\pi^2\mu_I^2}{2}
\left(
1-\frac{m_\pi^2}{\mu_I^2}
\right)^2,
\qquad \mu_I>m_\pi.
\label{eq:pressure_LO}
\end{equation}
Combining this expression with the
corresponding isospin density gives
\begin{equation}
\epsilon_{\rm LO}
=
\frac{f_\pi^2}{2}
\left(
\mu_I^2+2m_\pi^2
-\frac{3m_\pi^4}{\mu_I^2}
\right).
\label{eq:energy_LO}
\end{equation}
Introducing $x=\mu_I/m_\pi$, the normalized
LO energy density becomes
\begin{equation}
\frac{\epsilon_{\rm LO}}{\epsilon_{\rm SB}}
=
\frac{16\pi^2 f_\pi^2}{3m_\pi^2}
\left(
\frac{1}{x^2}
+\frac{2}{x^4}
-\frac{3}{x^6}
\right).
\label{eq:normalized_energy}
\end{equation}
This expression reaches its maximum at
\begin{equation}
x_{\rm max}^{\rm LO}
=
\sqrt{\sqrt{13}-2}
\simeq 1.267,
\label{eq:energy_peak}
\end{equation}
as analytically established in
Ref.~\cite{Carignano:2016rvs}.
The corresponding maximum value is
\begin{equation}
\left(
\frac{\epsilon_{\rm LO}}{\epsilon_{\rm SB}}
\right)_{\max}
=
\frac{32\pi^2 f_\pi^2}{729m_\pi^2}
(35+13\sqrt{13})
\simeq 15.479.
\label{eq:energy_peak_value}
\end{equation}

\begin{figure}[t]
\includegraphics[width=0.48\textwidth]{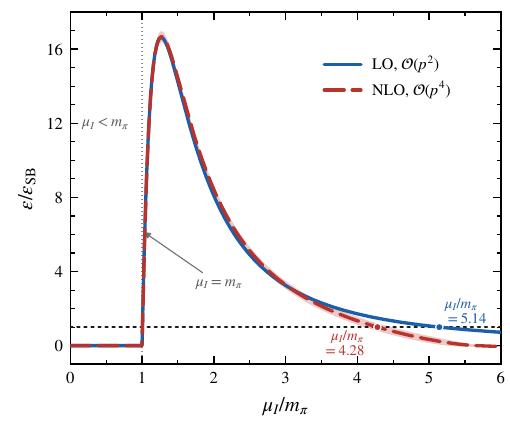}
\caption{Energy density normalized to the free-quark
SB limit,
$\epsilon/\epsilon_{\rm SB}$, as a function
of $\mu_I/m_\pi$.
The blue solid and red dashed
lines denote the LO and NLO results,
respectively.
The shaded band indicates
the uncertainty in the NLO prediction.
The horizontal dashed line marks
$\epsilon/\epsilon_{\rm SB}=1$, while
the vertical dotted line indicates the
onset of pion condensation at
$\mu_I=m_\pi$.
}
\label{fig:EEsb}
\end{figure}

The normalized energy density in
Fig.~\ref{fig:EEsb} exhibits a pronounced
maximum shortly above the condensation
threshold.
In the normal phase, the vacuum-subtracted
energy density vanishes as a consequence of
the Silver-Blaze property. Above the
threshold, the normalized energy density
increases rapidly and reaches its maximum
near $\mu_I/m_\pi\simeq1.3$, consistent
with the analytic LO result in
Eq.~(\ref{eq:energy_peak}).
The NLO correction produces only a modest
change in the peak region.
The persistence of this structure
at NLO indicates that the near-threshold
maximum is already captured by the LO
chiral equation of state.

Beyond the maximum, the ratio
$\epsilon/\epsilon_{\rm SB}$ decreases
with increasing chemical potential.
This behavior is primarily associated
with the different chemical-potential
dependence of the interacting energy
density and the free-quark reference.
In particular, the LO energy density
grows as $\mu_I^2$ in its formal
large-$\mu_I$ limit, whereas
$\epsilon_{\rm SB}$ scales as $\mu_I^4$.
The decreasing ratio therefore does not,
by itself, imply a decrease in the
energy density of the interacting system.

The monotonicity of the energy
density itself is instead governed by
\begin{equation}
\frac{d\epsilon}{d\mu_I}
=
\mu_I\chi_I.
\label{eq:energy_derivative}
\end{equation}
For positive $\mu_I$, a positive
susceptibility implies that the energy
density increases monotonically with
chemical potential.
If the extrapolated NLO
susceptibility becomes negative,
the energy density must decrease
along the same branch. Such a decrease
would reflect the same violation of
thermodynamic stability identified
through $\chi_I$, rather than an
independent feature of the equation
of state.
It should be regarded as a limitation
of the truncated NLO description,
rather than a physical prediction
for the high-density QCD equation
of state.

We next investigate the squared
speed of sound, which characterizes
the stiffness of the equation of
state and provides a complementary
probe of its thermodynamic response.
At zero temperature, it is defined by
\begin{equation}
c_s^2
=
\frac{dP}{d\epsilon},
\label{eq:csdef}
\end{equation}
where the derivative is evaluated
along the equilibrium equation of
state. Using $n_I=dP/d\mu_I$ and
Eq.~(\ref{eq:energy_derivative}),
we obtain
\begin{equation}
c_s^2
=
\frac{n_I}{\mu_I\chi_I}.
\label{eq:csT0}
\end{equation}
This relation shows explicitly that
the sound speed depends on both the
isospin density and its susceptibility.
It also provides a consistency check
between independently evaluated
thermodynamic observables.

At LO, the squared speed of sound
in the condensed phase is
\begin{equation}
c_{s,\rm LO}^2
=
\frac{
1-m_\pi^4/\mu_I^4
}{
1+3m_\pi^4/\mu_I^4
},
\qquad \mu_I>m_\pi.
\label{eq:cs_LO}
\end{equation}
It vanishes continuously as
$\mu_I\rightarrow m_\pi^+$ and
increases monotonically with
chemical potential.

\begin{figure}[t]
\includegraphics[width=0.48\textwidth]{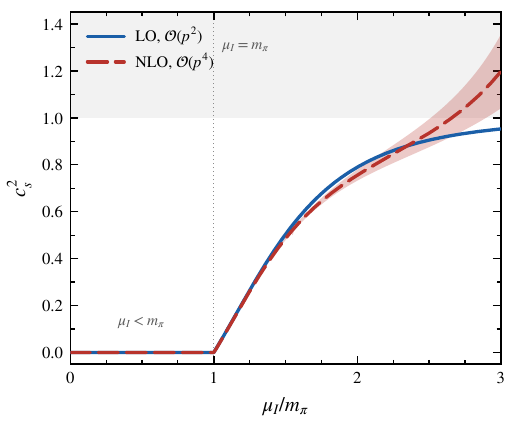}
\caption{Squared speed of sound $c_s^2$ as a
function of $\mu_I/m_\pi$ in the
pion-condensed phase.
The blue solid and red dashed
lines represent the LO and NLO
results, respectively,
and the shaded band denotes the
NLO uncertainty. The vertical
dotted line marks the condensation
threshold $\mu_I=m_\pi$.
}
\label{fig:cs2}
\end{figure}

The sound-speed results are
presented in Fig.~\ref{fig:cs2}.
Below the condensation threshold,
the system remains in the vacuum
state, where both the pressure and
energy density are independent
of $\mu_I$. Accordingly, the
sound speed associated with a
finite-density medium is not
defined in this region. Immediately above the transition,
$c_s^2$ increases continuously
from zero, reflecting the stiffening
of the pion-condensed equation of
state. The LO and NLO predictions
remain close near the condensation
threshold. At intermediate chemical
potentials, the NLO result is
slightly below the LO curve, while
the two predictions approach and
eventually cross at larger values
of $\mu_I$ within the plotted
interval.
The NLO correction thus
changes the stiffness in a
chemical-potential-dependent manner,
rather than producing a uniform
softening or stiffening.

An important feature of the LO
result is its formal large-$\mu_I$
limit,
\begin{equation}
\lim_{\mu_I\to\infty}
c_{s,\rm LO}^2=1.
\label{eq:cs_LO_limit}
\end{equation}
This behavior differs from the
asymptotic conformal limit of QCD,
$c_s^2=1/3$. The discrepancy
reflects the limited domain of
applicability of the pion-based
effective description, whose
degrees of freedom are not
appropriate for describing
asymptotically dense quark matter.
Exceeding $c_s^2=1/3$ at
finite density does not, however,
constitute a violation of causality;
the relevant causal bound is
$c_s^2\leq1$ in units where the
speed of light is unity.

Moreover, Eq.~(\ref{eq:csT0})
shows that a vanishing susceptibility
at nonzero isospin density would
produce a singularity in the
sound-speed expression.
For positive $n_I$ and
$\mu_I$, the causal bound further
requires $\mu_I\chi_I\geq n_I$.
Consequently, an extrapolated branch
can violate causality while its
susceptibility is still positive,
before reaching $\chi_I=0$.
The zero crossing of the extrapolated
NLO susceptibility signals the loss
of a regular, thermodynamically
stable equation of state within
this approximation.
Values obtained beyond a
violation of stability or causality
cannot be interpreted as physical
sound speeds of QCD matter.

To characterize the local
relation between pressure and energy
density, we introduce the polytropic index~\cite{Wang:2025lwv,Annala:2019puf}
\begin{equation}
\gamma
=
\frac{d\ln P}{d\ln\epsilon}
=
\frac{\epsilon}{P}c_s^2,
\label{eq:gamma_def}
\end{equation}
defined in the condensed
phase where $P$ and $\epsilon$
are positive.
Combining the LO expressions for
the pressure, energy density,
and sound speed yields
\begin{equation}
\gamma_{\rm LO}
=
\frac{
(1+m_\pi^2/\mu_I^2)
(1+3m_\pi^2/\mu_I^2)
}{
1+3m_\pi^4/\mu_I^4
}.
\label{eq:gamma_LO}
\end{equation}
In particular, the LO result
approaches
\begin{equation}
\lim_{\mu_I\to m_\pi^+}
\gamma_{\rm LO}=2,
\qquad
\lim_{\mu_I\to\infty}
\gamma_{\rm LO}=1.
\label{eq:gamma_limits}
\end{equation}
It also exhibits a maximum at
\begin{equation}
\left(\frac{\mu_I}{m_\pi}\right)_{\gamma,\rm max}
=
3^{1/4}\simeq 1.316,
\quad
\gamma_{\rm LO}^{\rm max}
=
1+\frac{2}{\sqrt{3}}
\simeq2.155.
\label{eq:gamma_peak}
\end{equation}

\begin{figure}[t]
\includegraphics[width=0.48\textwidth]{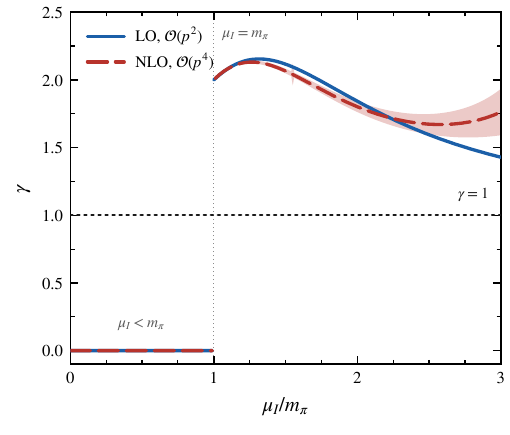}
\caption{Polytropic index $\gamma$
as a function of $\mu_I/m_\pi$
in the pion-condensed phase.
The blue solid and red dashed
lines denote the LO and NLO results,
respectively,
and the shaded band indicates
the NLO uncertainty. The horizontal
dashed line marks $\gamma=1$,
corresponding to the free-quark
SB reference. The vertical
dotted line indicates the
condensation threshold.
}
\label{fig:gamma}
\end{figure}

A nonmonotonic evolution of
the polytropic index
is evident in Fig.~\ref{fig:gamma}.
The LO and NLO predictions both
approach $\gamma=2$ from the
condensed side of the transition.
This limiting value follows
from the near-threshold scaling
$P\propto(\mu_I-m_\pi)^2$ and
$\epsilon\propto\mu_I-m_\pi$
for a regular second-order onset.
With increasing chemical potential,
$\gamma$ initially rises above
this value, develops a maximum,
and subsequently decreases.
The LO peak is consistent with
the analytic result in
Eq.~(\ref{eq:gamma_peak}).

The NLO correction modifies both
the magnitude and the evolution
of the effective polytropic
exponent. Although the two
predictions remain close near
the transition, their separation
becomes more visible at higher
chemical potentials. In the
displayed range, the NLO curve
is slightly lower around the
maximum but eventually lies
above the LO result.
As for the sound speed,
the correction therefore changes
sign over the interval considered,
highlighting the nonuniform
effect of NLO contributions on
the local equation of state. 
For the free massless-quark
equation of state, $P=\epsilon/3$
and hence $\gamma=1$. The LO
chiral result formally approaches
the same value at large $\mu_I$,
but this agreement does not
imply convergence toward the
free-quark equation of state.
Indeed, the corresponding LO
sound speed approaches unity
rather than the conformal
value $1/3$.
The limit $\gamma=1$
indicates a locally linear relation
between pressure and energy density,
without fixing their proportionality
coefficient.
The behavior of $\gamma$ alone
is therefore insufficient to
establish the high-density
validity of the effective theory.

Taken together, these
observables distinguish agreement
with lattice data from the internal
consistency of the chiral equation
of state. The improved description
of the isospin density at NLO is
encouraging, but it does not by
itself establish the reliability
of quantities involving additional
derivatives of the pressure.
While the LO and NLO predictions
are generally close in the
vicinity of pion condensation,
their differences become more
pronounced as the chemical
potential increases.
In particular, a negative
susceptibility in the formal NLO
continuation implies a decreasing
energy density and an unphysical
sound-speed response. These features
are related consequences of the
same thermodynamic inconsistency,
rather than independent predictions
for dense QCD matter. 
These findings do not establish
a universal upper boundary for
the validity of CHPT,
since the range of quantitative
reliability depends on the
observable and on omitted
higher-order contributions.
Thermodynamic stability
and causality nevertheless provide
necessary consistency conditions
for the calculated equation of
state. Satisfying these conditions
does not guarantee convergence of
the chiral expansion, whereas
violating either condition excludes
a physical interpretation of the
corresponding extrapolated branch.

\section{Conclusions}
\label{sec:conclusions}

In this work, we have investigated the zero-temperature equation of state and thermodynamic response of finite-isospin matter within isospin-symmetric SU(2) CHPT through NLO. Using a common set of vacuum-matched parameters, we have compared LO and NLO predictions for the isospin density, susceptibility, energy density, squared speed of sound, and polytropic index. Both orders reproduce the Silver-Blaze behavior below $\mu_I=m_\pi$ and the second-order onset of pion condensation, characterized by a continuous isospin density and a finite jump in the susceptibility. The normalized energy density exhibits a pronounced maximum near $\mu_I/m_\pi\simeq1.3$, with its location already captured at LO. Its subsequent decrease reflects the growth of the SB limit relative to the interacting energy density and does not, by itself, imply a decrease in the physical energy density.

The LO and NLO predictions remain close near the condensation threshold, whereas their differences become increasingly pronounced at larger chemical potentials, particularly in the thermodynamic response functions. The squared speed of sound increases with $\mu_I$ in the pion-condensed region shown, whereas the polytropic index exhibits a broad maximum shortly above the condensation threshold at both orders. These distinct behaviors indicate that NLO corrections modify the stiffness of the equation of state in a chemical-potential-dependent manner. Comparison with lattice-QCD results indicates a modest improvement in the isospin density at NLO, although discrepancies persist. However, this improvement does not guarantee comparable accuracy for the susceptibility or squared speed of sound, which are more sensitive to the curvature of the pressure. Thus, agreement in the isospin density alone is insufficient to establish the reliability of CHPT for higher-order thermodynamic responses.

At larger chemical potentials, the limitations of the truncated NLO expansion become particularly evident. The extrapolated NLO squared speed of sound exceeds the causal bound $c_s^2\leq1$ while the susceptibility remains positive. Upon further extrapolation, the susceptibility vanishes at $\mu_I/m_\pi\simeq4.0$ and becomes negative thereafter. Meanwhile, the normalized NLO energy density crosses below the free-quark SB limit at $\mu_I/m_\pi\simeq4.28$, compared with $\mu_I/m_\pi\simeq5.14$ at LO. The exact identities $d\epsilon/d\mu_I=\mu_I\chi_I$ and $c_s^2=n_I/(\mu_I\chi_I)$ show that the vanishing susceptibility leads to a singular sound-speed response, while its negative branch entails a decreasing physical energy density. These unphysical features indicate a loss of reliability of the truncated NLO extrapolation rather than a physical instability of QCD matter. Overall, our results show that thermodynamic stability and causality provide complementary constraints on the applicability of CHPT, and that thermodynamic response functions offer sensitive diagnostics of chiral truncation effects beyond comparisons with individual lattice observables.

\section*{Acknowledgments}

We thank Jin-Bao Wang for useful discussions. This work is supported by  
the National Natural Science Foundation of China 
(Grant Nos.~12205093 and 12405054), the Natural Science Foundation of Hunan Province (Grant Nos.~2026JJ50352 and 2024JJ6210), and the Scientific Research Foundation of Hunan Provincial Education Department (Grant Nos.~25B0432 and 25C0302).

\bibliographystyle{aapmrev4-2}  
\bibliography{Ref}

\end{document}